# Learning complex magnetocrystalline anisotropy energy landscapes with physics-informed uncertainty-aware machine learning

Rishabh S. Udeshi,[1,2] Supantha Dey,[1,3] Paul C. Canfield,[1,4] Yaroslav Mudryk,[1] Ratul Chowdhury,[1,3] and Prashant Singh[1,5*]

[1]*Ames National Laboratory, U.S. Department of Energy, Iowa State University, Ames, IA 50011, USA*
[2]*The Pennsylvania State University, University Park, PA 16802, USA*
[3]*Department of Chemical and Biological Engineering, Iowa State University, Ames, IA, USA*
[4]*Department of Physics and Astronomy, Iowa State University, Ames, Iowa 50011, USA*
[5]*Department of Mechanical Engineering, Iowa State University, Ames, Iowa 50011, USA*

**Abstract:** Permanent-magnet (PM) design requires exploring vast chemical and structural landscapes in which magnetocrystalline anisotropy energy (MAE), the key intrinsic property driving magnetic hardness, remains unknown for most candidate systems. Here, we introduce a physics-informed, uncertainty-aware machine-learning framework based on a curated master dataset of 1,779 structurally diverse canonical magnetic compounds enriched with Curie temperature $T_C$ and saturation magnetization data. Following a cross-fitted residual audit, the optimized Extra-Trees/random-forest ensemble trained on the refined 1,423-compound cohort achieves $R^2 = 0.651$ on a held-out interpolation test and $R^2 = 0.506$ under element-set-grouped cross-validation, demonstrating measurable transfer to unseen chemical systems within the refined cohort. We subsequently deploy the calibrated models to screen 6,888 $\mathrm{L1_0}$ Fe–Co–X compositions and 1,740 $\mathrm{RE_2TM_{14}X}$ substitutions. For tetragonal FeCo, the model predicts $|K_u| = 1.70\ \mathrm{MJ\,m^{-3}}$, $T_C = 1219\ \mathrm{K}$, and a density-conditioned saturation polarization $J_s = 2.07\ \mathrm{T}$. Dilute substitutions reveal chemistry-dependent trade-offs rather than simultaneous optimization of all three properties. By coupling physics-guided descriptors with chemistry-aware validation, calibrated uncertainty, and Pareto ranking, this workflow down-selects large search spaces to candidates for explicit site-resolved relativistic calculations. The screening is conditional on the imposed prototypes and does not establish phase stability or synthesizability.

***Keywords:*** *Magnetocrystalline anisotropy; Permanent magnets; Physics-informed ML; Uncertainty quantification; Pareto front; $L1_0$ Fe-Co-X; $RE_2TM_{14}X$*

*** Corresponding author:** psingh84@ameslab.gov

## 1. Introduction

Permanent magnets (PMs) are foundational components enabling compact electric motors, generators, actuators, data-storage devices, and modern energy-conversion technologies. Their ideal maximum energy product scales quadratically with remanent magnetization, whereas resistance to self-demagnetization requires a combination of high uniaxial magnetocrystalline anisotropy energy (MAE) and a microstructure optimized to suppress reverse-domain nucleation [**1-4**]. For a uniaxial crystal, the leading anisotropy contribution is conventionally expressed as $E(\theta) = K_1 \, sin^2\theta$, yielding an anisotropy field of $H_A = 2K_1/(\mu_0 \mathrm{M_S})$. To evaluate magnetic viability, a convenient intrinsic hardness parameter is defined as $\kappa = \sqrt{[\mathrm{K}_1/(\mu_0 M_S^2)]}$. Values near or above unity are mandatory for a compact magnet to resist its own internal demagnetizing field, though practical coercivity is typically much smaller than $H_A$ due to local defects, stray fields, and thermal activation [**1,5,6**].

The microscopic origin of MAE is relativistic. Spin-orbit coupling (SOC) acts on anisotropic orbital populations defined by chemical bonding and the crystal field (CF). In second-order perturbation theory, the energy difference between two magnetization directions can be expressed schematically as $K \propto \xi^2 \, \Sigma_{o,u} \{ |\langle o|L_z|u\rangle|^2 - |\langle o|L_x|u\rangle|^2 \} / (\varepsilon_u - \varepsilon_0)$, where $\xi$ is the SOC constant and the sum connects occupied and unoccupied states [**7-9**]. This relationship maps out the exact physical signatures required for a transferable representation such as chemical identity, band filling, local spin moments, exchange splitting, structural symmetry, tetragonality, and CF energy scales. For rare-earth materials, it additionally dictates the inclusion of Stevens factors to describe the response of the open *4f* multiplet. [**10,11**].

Different material classes exploit distinct facets of this underlying physics. Rare-earth-transition-metal (RE-TM) magnets fuse a high-moment *3d* sublattice with strong *4f* single-ion anisotropy, whereas in ordered $L1_0$ phases, anisotropy is driven by chemical ordering and tetragonal symmetry breaking [**2,10,12-18**]. Concurrently, MnBi leverages hybridization between Mn *3d* and Bi *6p* states, while ferrites exploit uniaxial CF configurations embedded within oxide frameworks. This structural diversity and the variety of active mechanisms make universal, high-throughput MAE prediction notoriously difficult. Relativistic total-energy variations are small, frequently on the meV-per-atom scale, and remain highly sensitive to structural relaxation, precise chemical order, k-point density, exchange-correlation functionals, and finite-temperature magnetic disorder [**7-10,18**]. Consequently, reliable prediction requires descriptors that capture the coupled effects of chemistry, crystal symmetry, and SOC rather than composition alone.

Machine learning (ML) has shown promise in predicting magnetic ordering temperatures [**19-21**], saturation magnetization, and coercivity [**22**]. For permanent magnets, Halder et al. [**23**] combined ML and first-principles calculations to explore rare-earth-lean compositions under multiple magnetic-property objectives. Navrátil et al. [**24**] predicted DFT-derived anisotropy energies for 806 supported transition-metal dimer configurations using electronic and structural descriptors informed by SOC perturbation theory. Subsequent studies have extended ML-assisted discovery to RE-free Fe–Co-based magnets [**25**], substitution-dependent magnetic properties in $Nd_2Fe_{14}B$ [**26**], and strain-dependent anisotropy in Fe-based alloys using symmetry-sensitive descriptors [**27**]. Despite these advances, most models remain confined to specific chemical families or structural prototypes.

To address these limitations, we develop a physics-informed, uncertainty-aware machine learning (ML) framework for predicting intrinsic magnetic properties across chemically diverse bulk compounds. We retain the full curated MAE master table and enrich missing $T_C$ and $M_S$ values using property records from the Northeast Materials Database (NEMAD) [**21**] and independently trained auxiliary surrogates. Physics-guided feature engineering expands the representation, and model ensembles are evaluated under both random interpolation and element-set-grouped validation. The pipeline quantifies empirical prediction uncertainty for the auxiliary-property estimates and final MAE predictions. We then use the calibrated models to predict properties across $L1_0$ Fe-Co-X an $Nd_2Fe_{14}B$-type virtual substitution spaces and identify trade-offs through multi-objective Pareto analysis. In the tetragonal Fe-Co system, X substitutions on the Fe and Co sublattices are represented by imposed ordered-site paths rather than learned site preferences. This framework identifies promising property combinations and cases requiring higher-fidelity calculations. The Supporting Information (SI) documents dataset curation (**Table S1**), auxiliary-property models (**Table S2**), descriptor blocks (**Table S3**), estimator definitions (**Table S4**), the Pearson correlation matrix (**Fig. S1**), model comparison and residual auditing (**Figs. S2** and **S3**; **Table S5**), interval calibration (**Fig. S4**), experimental provenance (**Table S6**), virtual-screen predictions (**Table S7**), and Pareto membership (**Table S8**).

## 2. Methods

### 2.1. Data curation and target definition

The MAE target dataset was constructed from selected experimental anisotropy records available in the Northeast Materials Database (NEMAD) [**21**]. The initial anisotropy data collection comprised 5,337 source records, including 4,129 experimental records from NEMAD and 1,208 computational records from NovoMAG [**28**]. The computational records were excluded from the MAE target dataset used in this study. The experimental records were curated by examining property definitions, units, chemical compositions, structural information, and source provenance, resulting in a master dataset of 1,779 canonical compositions (**Fig. S5** and **Table S1**). These counts distinguish the initial data sources from the final curated dataset and should not be interpreted as a sequential record-attrition analysis or a reduction arising solely from deduplication. Throughout this study, the term master dataset refers to the complete set of 1,779 curated compositions, including entries subsequently flagged during residual analysis.

NEMAD extracts structured property records from published articles and handbooks, including scanned documents, through text/table conversion, language-model-based extraction, and subsequent cleaning and standardization [**21**]. Text-mined records are literature-derived observations rather than values generated de novo by a property-prediction model; extraction method alone does not establish experimental provenance. The source references and property labels were used to distinguish experimental-source anisotropy from computational data. The curated table maps chemical formulas and signed MAE values to descriptors including raw and reduced $c/a$ ratios, coordination numbers, crystal-field splittings, spin and orbital moments, SOC constants, rare-earth Stevens parameters, and crystal-system flags. Formulas were normalized to atomic fractions; repeated composition entries were aggregated using median numerical values and concatenated source strings. Canonicalization retained all 1,779 unique compositions. Because the source literature does not consistently encode the easy-axis/easy-plane sign, we retain the original signed records (including 166 negative entries) but train on the magnitude $|K_u|$. Prediction of the easy direction requires a separate, phase-specific signed-anisotropy analysis.

## 2.2. NEMAD enrichment and property surrogates

The auxiliary-property training tables were constructed from the broader NEMAD property records [**21**], independently of the 1,779-composition MAE master table. Reported Curie temperatures ($T_C$) were restricted to 1-2,000 K, formulas were canonicalized, and conflicting temperature values were aggregated by composition, yielding 15,528 records. For saturation magnetization, only records with explicitly compatible mass-specific units were retained and aggregated by canonical composition, yielding 1,662 formulas. We denote mass-specific saturation by $M_s$ ($\mathrm{A\ m^2\ kg^{-1}}$); the native $M_S$ labels in the validation plots and property tables refer to this quantity.

Exact-composition matching supplied observed $T_C$ and $M_s$ values for 260 (14.6%) and 54 (3.0%) of the 1,779 MAE compositions, respectively. The remaining 1,519 temperature and 1,725 saturation entries were estimated using the corresponding independently fitted surrogate. Thus, the auxiliary training counts are not subdivisions of the MAE master table, and the exact-match counts describe enrichment coverage rather than the full extent of compositional overlap. Neither auxiliary regression used MAE values as inputs or targets.

Separate Extra-Trees ensembles were trained for $T_C$ and $M_s$ using elemental fractions, configurational entropy, and transition-metal and heavy-SOC concentrations. Extra Trees randomizes candidate features and split thresholds, providing a computationally efficient bias–variance trade-off for heterogeneous composition descriptors [**29**]. Each ensemble used 180 trees, a feature-sampling fraction of 0.75, and a minimum leaf size of two. Three-fold cross-validation (CV) assessed held-out predictions for a deterministic 6,000-record $T_C$ subset and all 1,662 composition-aggregated $\sigma_s$ records (**Table 1** and **Table S2**). Tree-to-tree standard deviations provided raw uncertainty estimates, subsequently calibrated as described in **Section 2.5**. The estimator was selected for its efficiency and regularization properties; superiority over alternative auxiliary-property regressors has not been established by a matched benchmark.

## 2.3. Physics-informed feature engineering

The feature engineering pipeline yielded 166 numerical descriptors with sufficient variance across the dataset. To capture composition, we supplemented the core physical variables with elemental fractions, component counts, concentration ranges, $L_2$ and $L_3$ norms, and weighted atomic-number statistics (mean, variance, and min/max bounds). We explicitly modeled configurational entropy using the standard relation $\mathrm{H} = -\Sigma_i x_i ln x_i$, along with the effective component count exp(H). Categorical chemistry flags were implemented to distinguish structural families, including oxides, nitrides, carbides, borides, ferrites, and both E and *3d* intermetallics. To capture the non-linear physics governing Eq. (2), we constructed explicitly coupled features representing spin–orbital, SOC–orbital, and SOC–spin interactions, alongside $\xi^2/|\Delta_{CF}|$,, crystal-field-weighted Stevens factors, and structural spin/orbital-SOC-tetragonality proxies. We also introduced property cross-terms, mixing $T_C$ and $M_S$ with local moments, spin states, and tetragonality metrics. Crucially, missing-value indicators and the joint normalized surrogate uncertainty were fed directly into the model, forcing the learner to differentiate between true experimental measurements and heavily imputed, chemically distant surrogate data.

## 2.4. Model training, testing and validation

We evaluated Ridge regression, distance-weighted k-nearest neighbors (kNN), optimized random forests (RF), Extra Trees, XGBoost, and a median baseline using identical data partitions [**29-32**]. Preprocessing was fitted within each training fold, including median imputation with missingness indicators, near-zero-variance feature removal, pairwise correlation pruning, univariate F-selection, and robust scaling for linear and distance-based models. Maximum feature-retention thresholds were 120 for tree-based models, 100 for Ridge, and 70 for kNN. An initial two-fold cross-fitted RF ensemble provided a diagnostic residual audit over all 1,779 canonical compositions. The absolute out-of-fold residual was $e_i = |y_i - \hat{y}_i^{\mathrm{OOF}}|$, and the cutoff was $e_{\mathrm{cut}} = min(Q_{0.80}(e), \mathrm{median}(e) + 4 \times 1.4826 \times \mathrm{MAD}(e))$, where $Q_{0.80}(e)$ is the empirical 80th percentile and MAD is the median absolute deviation. The factor 1.4826 scales MAD to the standard deviation of a normal distribution. The 356 entries exceeding the cutoff were retained in the master dataset but excluded from the refined 1,423-compound regression cohort (the subset used for primary MAE modeling). Large cross-fitted residuals indicate model–data disagreement, not proof of erroneous measurements. As this audit preceded the subsequent training/test partition, reported model scores are conditional on the refined cohort rather than independent estimates of accuracy over all 1,779 compounds (**Section S5**).

The refined dataset was subsequently partitioned into a target-stratified 80/20 training/test split, with model selection driven by out-of-fold predictions on the training data. A non-negative least-squares meta-learner selected a blend of Extra-Trees and optimized RF, assigning weights of 0.750 and 0.250, respectively. We evaluate model performance across four conditions: the training fit, the held-out random test, random three-fold cross-validation, and three-fold StratifiedGroupKFold validation utilizing the element-set chemical system as the grouping variable. Critically, the random split quantifies intra-domain interpolation within represented chemical neighborhoods, whereas the element-grouped split provides a more stringent assessment of transfer to unseen element sets within the refined cohort.

## 2.5. Uncertainty quantification

Initial pointwise uncertainty metrics were derived using model-specific statistical formulations. For the random forest and Extra-Trees architectures, raw variance was captured via the standard deviation across individual tree estimators. XGBoost relied on a bootstrap ensemble wrapper, while kNN computed the distance-weighted variance of neighboring target values. For Ridge regression, uncertainty was mapped by multiplying the residual variance by a ridge-leverage term within the transformed feature space. The final optimized blend dynamically fused these constituent variances with a cross-model disagreement metric.

For each model, raw uncertainty was calibrated against held-out residuals from random CV. The normalized nonconformity score for observation $i$ was $a_i = \frac{|y_i - \hat{y}_i^{\mathrm{OOF}}|}{max(s_i, s_{\mathrm{floor}})}$, where $s_i$ is the raw predictive standard deviation and $s_{\mathrm{floor}}$ is a positive uncertainty floor. The multiplier $q_{0.95} = Q_{0.95}(a_i)$ is the empirical 95th percentile of these normalized scores. The calibrated prediction interval is $\mathrm{PI}_{0.95}(x) = [max(0, \hat{y}(x) - q_{0.95}s(x)), \hat{y}(x) + q_{0.95}s(x)]$, with the lower bound clipped at zero for the non-negative target. This normalized residual calibration is related to conformal uncertainty quantification [**33**]. The same procedure was applied independently to the auxiliary $T_C$ and $\sigma_s$ models. The reported coverages are empirical marginal coverages, not guarantees for every chemical family or for an individual extrapolative prediction (**Section S6** and **Fig. S4).**

## 2.6. Prototype-conditioned virtual screening

Two virtual composition spaces were constructed under prescribed structural priors. First, tetragonal $\mathrm{L1_0}$ Fe-Co-X ternaries were sampled at 2.5 at.% intervals for X = Sc, Ti, V, Cr, Mn, Ni, Cu, and Zn, generating 861 grid points per ternary (6,888 points in total). A coordination number of 12 was imposed, and the tetragonal $c/a$ ratio was estimated using an Extra-Trees surrogate trained on tetragonal, high-coordination, non-oxide records within $0.80 \leq c/a \leq 1.20$. The ordered FeCo parent contains inequivalent Fe and Co sublattices (represented here by the *1a* and *1d* Wyckoff sites). Two substitution paths were defined, with $y$ denoting the fraction of the substituted sublattice ($0 \leq y \leq 1$). The Fe-site path, X@Fe, corresponds to $(\mathrm{Fe}_{1-y}\mathrm{X}_y)\mathrm{Co}$, with overall atomic fractions $x_{\mathrm{Co}} = 0.5, x_{\mathrm{Fe}} = (1 - y)/2, x_{\mathrm{X}} = y/2$. The Co-site path, X@Co, corresponds to $\mathrm{Fe}(\mathrm{Co}_{1-y}\mathrm{X}_y)$, with $x_{\mathrm{Fe}} = 0.5, x_{\mathrm{Co}} = (1 - y)/2, x_{\mathrm{X}} = y/2$. These paths impose single-sublattice substitution rather than predict site preference. Compositions outside the paths lack a unique site assignment and may represent mixed occupancy, antisite defects, or off-stoichiometric configurations.

The second space comprised fixed $\mathrm{RE_2TM_{14}X}$ stoichiometries, with RE = La-Lu, 29 transition metals (TM), and X = P, C, N, or O, yielding 1,740 candidates. The $c/a$ and coordination-number priors were taken from the $\mathrm{Nd_2Fe_{14}B}$ prototype record in the curated dataset. Pm-containing compositions were retained in the raw screening output but excluded from the final rankings because promethium has no stable isotopes.

For both spaces, CF splitting, spin and orbital moments, SOC constants, and rare-earth Stevens factors were estimated using specialized Extra-Trees descriptor surrogates conditioned on composition and prototype parameters. The fitted auxiliary models from **Section 2.2** were reused without retraining to predict $T_C$ and $M_s$. These predictions and their calibrated uncertainties were incorporated into the 166-feature representation supplied to the separate physics-informed MAE ensemble. For graphical representation, mass-specific saturation was converted to saturation polarization (T) using $J_s = \mu_0 M_S = \mu_0 \rho_{\mathrm{mix}} M_s$, where $\rho_{\mathrm{mix}}$ is the composition-dependent ideal-mixture density and $M_S$ is the volumetric saturation magnetization (**Section S2**). Interval bounds were converted using the same density factor, without propagating density uncertainty. The auxiliary models are composition-based and the MAE descriptors are compositionally averaged; neither resolves distinct site occupancies at identical composition. All predictions are conditional on the imposed prototypes, with no explicit assessment of thermodynamic stability, dynamical stability, chemical ordering, or synthesis kinetics.

### 2.7. Pareto-front construction

The Pareto analysis maximized three intrinsic properties, $(|K_{\mathrm{u}}|, M_{\mathrm{s}}, T_{\mathrm{C}})$, using the native mass-specific saturation target. The reference pool comprised quality-screened compositions from the curated table satisfying $T_C \geq 300\ \mathrm{K}$. Virtual $\mathrm{L1_0}$ Fe-Co-X candidates were restricted to the two single-sublattice paths (**Section 2.6**), with $0.025 \leq x_X \leq 0.30$, $T_C \geq 400\ \mathrm{K}$, and $M_s \geq 50\ \mathrm{A\ m^2\ kg^{-1}}$; equiatomic FeCo was included as an anchor. The $\mathrm{RE_2TM_{14}X}$ candidates excluded Pm and were screened using $T_C \geq 300\ \mathrm{K}$ and $M_s \geq 35\ \mathrm{A\ m^2\ kg^{-1}}$. A candidate was classified as nondominated if no other eligible point was at least as good in all three objectives and strictly better in at least one. Front membership was evaluated using the property means, with calibrated prediction intervals retained for candidate-level interpretation (**Table S8**). **Figure 5a** presents a projection in anisotropy-saturation-polarization space ($|K_u|$–$J_{\mathrm{s}}$), with $T_C$ encoded by color. Because density varies with composition, $J_{\mathrm{s}}$ is used for visualization rather than as a substitute for $\sigma_s$ in determining front membership. The resulting ranking identifies property trade-offs, not statistically established superiority or phase stability.

## 3. Results

### 3.1. The data-workflow and phase-dependent MAE distribution

**Figure 1a** shows the workflow, from data curation and NEMAD enrichment to physics-informed feature engineering, out-of-fold error auditing, and uncertainty-calibrated MAE modeling. Our magnet database consists of literature data on MAE alongside elemental compositions, crystal symmetries, lattice distortions, local spin and orbital moments, spin-orbit coupling (SOC), crystal field (CF) splitting, and rare-earth Stevens factors. Standardizing formulas via canonicalization yielded 1,779 unique compounds spanning 889 distinct element-set chemical systems.

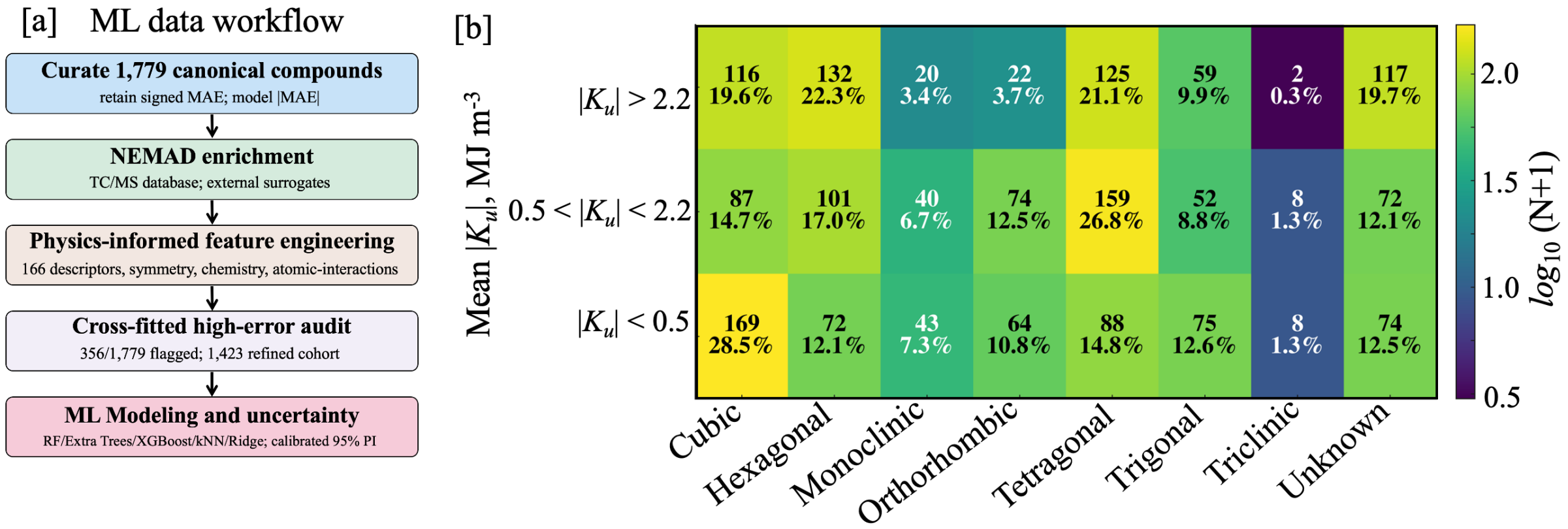

**Figure 1.** (a) End-to-end workflow for canonicalization, NEMAD enrichment, physics-informed feature engineering, cross-fitted high-error auditing, and uncertainty-calibrated MAE modeling. Of 1,779 canonical compounds, 356 were identified by out-of-fold residual diagnostics, leaving a refined 1,423-compound modeling cohort. (b) Crystal-system distribution across weak ($|K_u| < 0.5$), moderate ($0.5 < |K_u| < 2.2$), and high ($|K_u| > 2.2$ $MJ.m^{-3}$) anisotropy regimes. Cell color represents $\log_{10}(N+1)$, where N is the number of compounds, and cell annotations report N and its percentage contribution within the corresponding anisotropy regime. Sparsely populated cells should not be interpreted as statistically representative crystal-system trends.

**Figure 1b** shows the crystal-system-resolved populations in the weak, moderate, and high $|K_u|$ regimes, with the boundaries at 0.5 and 2.2 $\mathrm{MJ\,m^{-3}}$. Each matrix cell reports the compound count $N$ and its percentage contribution within the corresponding regime; color represents $log_{10}(N + 1)$ rather than the within-bin mean anisotropy. Each regime contains 593 compounds. In particular, the high-anisotropy triclinic category contains only two compounds (0.34% of that regime), so its occurrence is not evidence that triclinic symmetry intrinsically favors strong anisotropy. Although tetragonal, hexagonal, cubic, and unclassified structures occur among the high-anisotropy entries, macroscopic crystal-system labels are coarse descriptors, where rare-earth anisotropy depends more directly on local point symmetry and the crystal-electric-field environment. These populations characterize the curated dataset rather than symmetry-based selection rules or intrinsic probabilities of high anisotropy.

## Auxiliary-property model performance and MAE data analysis

Exact-composition matching provided $T_C$ for 260 compounds and compatible mass-specific saturation for 54. The independent auxiliary models populated only the missing values (**Section 2.2**). The $T_C$ surrogate (**Fig. 2a**) used 15,528 training records and achieved $R^2_{\mathrm{CV}} = 0.785$, MAE = 74.7 K, and RMSE = 122.6 K on a deterministic 6,000-record three-fold CV sample. The $M_s$ surrogate (**Fig. 2b**) used 1,662 composition-aggregated records and achieved $R^2_{\mathrm{CV}} = 0.707$, MAE = 17.0 and RMSE = 26.7 $\mathrm{A\,m^2\,kg^{-1}}$. The models capture the principal property trends, but their calibrated mean 95% prediction-interval widths are 413.9 K and 96.5 $\mathrm{A\,m^2\,kg^{-1}}$, respectively. Their empirical coverages of 0.950 and 0.947 indicate satisfactory overall calibration; equivalent coverage is not established for every chemical family. Surrogate-filled values therefore remain estimates rather than experimental measurements. Validation statistics are summarized in **Table 1** and **Table S2**.

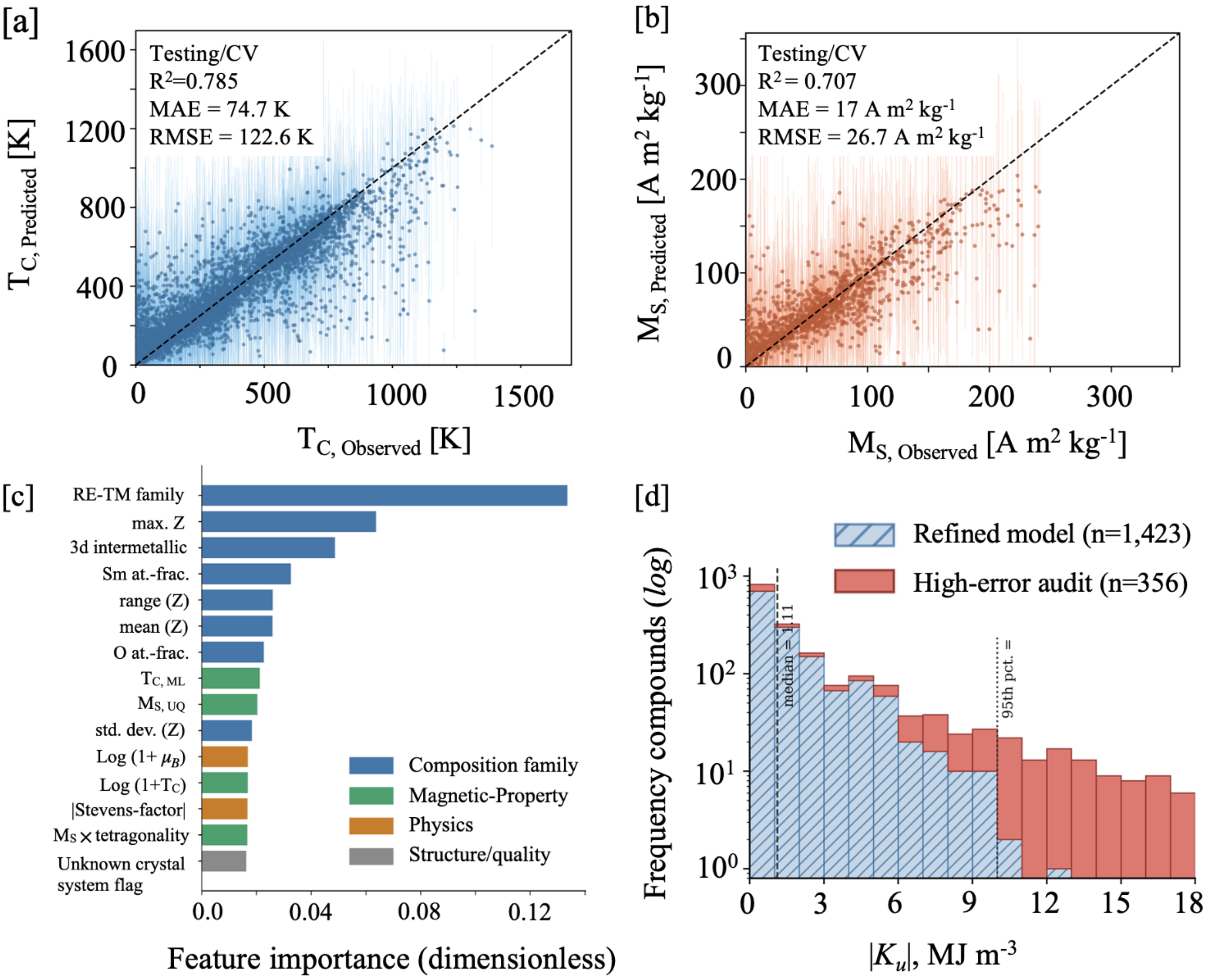

**Figure 2.** Auxiliary-property performance, descriptor importance, and MAE data-quality analysis. (a) Three-fold out-of-fold $T_C$ predictions for the deterministic 6,000-record sample. (b) Three-fold out-of-fold mass-specific saturation predictions for 1,662 composition-aggregated records (native $M_S$ label, in $\mathrm{A\ m^2\ kg^{-1}}$). Vertical bars show calibrated 95% prediction intervals, and dashed lines denote ideal agreement. (c) Leading native tree-ensemble feature importances (dimensionless) for the selected Extra-Trees/RF blend; colors distinguish descriptor families. (d) Frequency distribution of $|K_u|$ in the refined 1,423-compound regression cohort and the 356-record cross-fitted high-error audit, shown on a logarithmic frequency scale. The high-anisotropy tail contains a disproportionate number of flagged records.

**Figure 2c** outlines the nonlinear feature importance hierarchy for the blended Extra-Trees and Random Forest model. RE-TM family membership emerges as the top descriptor. This is followed closely by a mix of compositional and structural features: maximum atomic number, the *3d*-intermetallic indicator, atomic-number range and mean, oxygen fraction, $T_C$, $M_S$ uncertainty, and atomic-number variance. Orbital moments, Stevens factors, and tetragonality-related structural interactions round out the top predictors. The prominent role of the Sm atomic-fraction reflects its prevalence in high-anisotropy rare-earth compounds. Crucially, these importance rankings track predictive utility within this specific ensemble; they do not imply independent causal effects, especially given the heavy correlation among descriptors. The Pearson correlation matrix (**Fig. S1**) confirms that no single scalar descriptor dictates $|K_u|$. The strongest linear coefficients are modest: atomic-number range (r = 0.286), maximum atomic number (0.265), the RE-TM family flag (0.237), the 3d-intermetallic flag (-0.232), Sm fraction (0.218), the Stevens-factor norm (0.218), atomic-number standard deviation (0.201), and crystal field (CF) splitting (0.190). These low-to-moderate values are physically expected for a perturbative property governed by a complex interplay of spin-orbit matrix elements, orbital occupations, lattice symmetry, and electronic-energy denominators.

As shown in **Fig. 2d**, the overall MAE distribution is strongly right skewed. Most of the refined 1,423-compound cohort lies below approximately 3 $\mathbf{MJ\,m^{-3}}$, whereas the high-error audit is disproportionately represented in the long $\boldsymbol{|K_u|}$ tail (**Fig. S3**). The 356 records flagged by the cross-fitted audit remain in the master dataset; they were excluded only from the refined-cohort regression analysis. This pattern is consistent with greater sensitivity to phase assignment, temperature, sample form, and unit conventions at high anisotropy, although large residuals alone do not identify which records are experimentally erroneous. **Figure 2d** provides the continuous anisotropy distribution, while **Fig. 1b** provides complementary crystal-system-resolved populations within three predefined anisotropy regimes.

**Table 1.** Auxiliary-property surrogate performance and empirical marginal 95% prediction-interval (PI) calibration. The saturation model is evaluated in its native mass-specific units; the CV records are validation samples, not the counts of MAE compounds with exact matches.

| Property | Training records | CV records | CV $R^2$ | MAE | RMSE | 95% coverage | Mean PI width |
|---|---|---|---|---|---|---|---|
| $T_{\mathrm{C}}$ (K) | 15,528 | 6,000 | 0.785 | 74.7 K | 122.6 K | 0.950 | 413.9 K |
| $\mathrm{M_S}$ ($\mathrm{A\,m^2\,kg^{-1}}$) | 1,662 | 1,662 | 0.707 | 17.0 | 26.7 | 0.947 | 96.5 |

## 3.2. The magneto-crystalline anisotropy model development

The MAE ensemble reproduces the 1,138-compound training subset closely (**Fig. 3a**; $R^2 = 0.993$, MAE = 0.112 $\mathrm{MJ\,m^{-3}}$), demonstrating representational capacity rather than transfer accuracy. Random three-fold out-of-fold predictions for the refined cohort (**Fig. 3b**) give $R^2 = 0.662$, MAE = 0.781 and RMSE = 1.136 $\mathrm{MJ\,m^{-3}}$, while the held-out random test gives $R^2 = 0.651$. The similar random-CV and holdout scores indicate consistent interpolation performance within the refined cohort. Physically motivated descriptors, including $\xi^2/|\Delta_{\mathrm{CF}}|$, orbital-moment-SOC, crystal-field–Stevens-factor, and saturation–tetragonality interactions, approximate the coupled electronic mechanisms that govern anisotropy (**Section 2.3**; **Fig. 2c**; **Table S3**). Their inclusion and predictive importance support the physical grounding of the representation, but neither feature importance nor comparison of different learners isolates the accuracy gain due to any individual descriptor block. A matched descriptor-ablation study would be needed to quantify this contribution. The empirical 95% intervals broaden for larger observed anisotropies, reflecting the sparse and heterogeneous high-anisotropy region; their coverage is summarized in **Table 2** and **Fig. S4**.

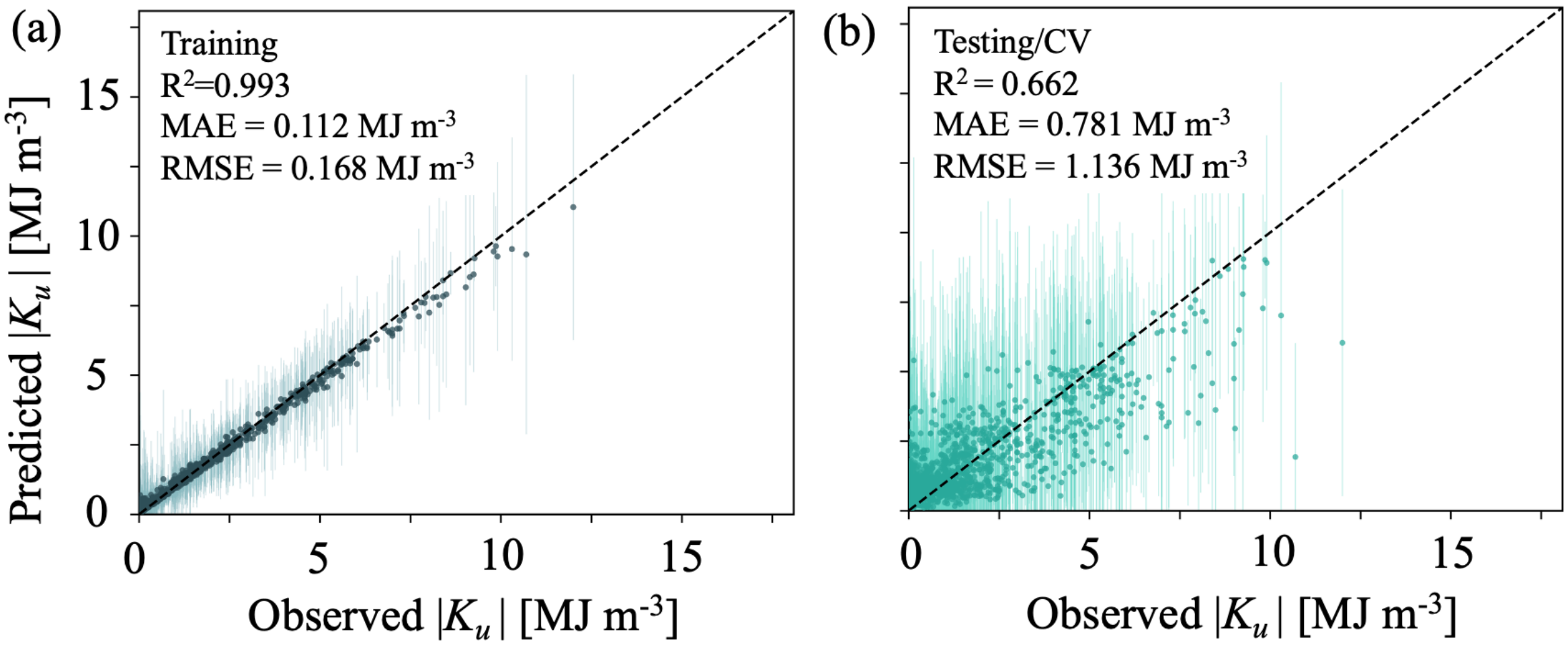

**Figure 3.** Uncertainty-aware performance of the selected physics-informed MAE blend. **(a)** Training fit for the 1,138-compound training subset. **(b)** Random three-fold out-of-fold predictions for all 1,423 compounds in the refined cohort. Vertical lines are calibrated 95% prediction intervals, and the dashed line denotes ideal agreement.

Element-set-grouped cross-validation provides a more stringent benchmark for materials discovery. Standard random splits allow models to interpolate between closely related compositions or alloy series shared across folds, masking true generalizability (**Table 2**). Grouping by element set reduces this source of overlap by forcing predictions on entirely unseen chemical systems. Moving from random interpolation ($R^2 = 0.662$) to this domain-transfer framework drops the metric by 0.156 to $R^2 = 0.506$. This gap quantifies the chemical-domain-shift penalty. Retaining an $R^2 > 0.50$ for unseen element sets is robust, given that the model must simultaneously transfer across shifts in elemental identity, electronic structure, crystal fields, and magnetic sublattices.

**Table 2.** Random and element-set-grouped out-of-fold MAE (MJ.m$^{-3}$). The grouped split estimates transfer to new chemical systems and is therefore the more conservative discovery metric.

| Model | Random-CV | | Grouped-CV | | Random coverage | Grouped coverage |
| --- | --- | --- | --- | --- | --- | --- |
| | **$R^2$** | **MAE** | **$R^2$** | **MAE** | | |
| Optimized RF | 0.585 | 0.878 | 0.494 | 0.957 | 0.949 | 0.941 |
| Extra Trees | 0.665 | 0.764 | 0.495 | 0.920 | 0.949 | 0.952 |
| XGBoost | 0.605 | 0.852 | 0.493 | 0.942 | 0.949 | 0.942 |
| kNN | 0.493 | 0.957 | 0.372 | 1.051 | 0.949 | 0.924 |
| Ridge | 0.353 | 1.128 | 0.325 | 1.147 | 0.949 | 0.944 |
| Selected blend | 0.662 | 0.781 | 0.506 | 0.920 | 0.949 | 0.950 |

The model comparison also shows the benefit of nonlinear learning with the present feature representation. Extra Trees achieves $R^2 = 0.665$ in random CV, compared with 0.353 for Ridge, reducing the random-CV MAE from 1.128 to 0.764 $\mathrm{MJ\,m^{-3}}$ (approximately 32%; **Table 2**). The final blend does not improve random-CV point accuracy over Extra Trees alone ($R^2 = 0.662$ versus 0.665), but it gives the highest element-set-grouped $R^2 = 0.506$, ties Extra Trees for the lowest grouped MAE (0.920 $\mathrm{MJ\,m^{-3}}$), and achieves empirical grouped coverage of 0.950. XGBoost also performed competitively but did not receive a nonzero weight in the non-negative least-squares blend. Thus, selection of the final MAE model emphasizes measured transfer performance and uncertainty rather than the maximum interpolation score (**Fig. S2**; **Tables S3-S5**).

### 3.3. Permanent magnet candidate comparison

In **Table 3**, we selected eight chemically diverse candidates as a cross-property audit using noncubic symmetry, positive observed anisotropy, exact-formula NEMAD $T_C \geq 400$ K, compatible $M_S \geq 40$ A $m^2$ $kg^{-1}$, and available out-of-fold MAE prediction. The observed properties in Table 3 are not guaranteed to share the same phase, temperature, or sample form; record-level DOI provenance is provided in **Table S6**. $Nd_2Fe_{14}B$ is reproduced closely, with $|K_u|_{ML}$ = 4.53 $MJ.m^{-3}$ vs. 4.47 $MJ.m^{-3}$ and $T_{C, ML}$ = 588 K versus 585 K; the comparison is consistent with the original Nd-Fe-B literature and the phase-specific source record [**34,35**]. $Pr_5Co_{19}$ and $Pr_2Co_7H_{2.5}$ retain high anisotropy but show broader cross-property uncertainty [**36,37**]. The conservative predictions for $SmFe_{10}V_2$ and $SrFe_{11.5}Al_{0.5}O_{19}$ reflect the sensitivity of $ThMn_{12}$ and hexaferrite properties to phase fraction and substitutional site occupancy [**38,39**]. The $BaNi_2Fe_{16}O_{27}$, MnAl, and MnBi comparisons are anchored to the original experimental studies of W-type ferrites, $L1_0$ Mn-Al-C, and MnBi, respectively [**17,40,41**].

**Table 3.** Observed and predicted properties of representative PMs. $M_S$ units are A $m^2$ $kg^{-1}$, $|K_u|$ units are MJ $m^{-3}$ (**Table S6**).

| Material | Crystal system | $\lvert K_u\rvert_{Obs.}$ [MJ $m^{-3}$] | $\lvert K_u\rvert_{ML}$ | $T_{C, obs.}$ (K) | $T_{C, ML}$ | $M_{S, Obs.}$ [A $m^2$ $kg^{-1}$] | $M_{S, ML}$ |
|---|---|---|---|---|---|---|---|
| $\mathbf{Nd_2Fe_{14}B}$ | tetragonal | 4.47 | 4.53 | 585 | 588 | 159.0 | 149.8 |
| $\mathbf{Pr_5Co_{19}}$ | trigonal | 6.17 | 4.93 | 690 | 699 | 83.0 | 61.0 |
| $\mathbf{Pr_2Co_7H_{2.5}}$ | hexagonal | 5.73 | 5.60 | 666 | 605 | 77.0 | 74.5 |
| $\mathbf{SmFe_{10}V_2}$ | tetragonal | 6.57 | 2.63 | 594 | 597 | 83.0 | 104.8 |
| $\mathbf{SrFe_{11.5}Al_{0.5}O_{19}}$ | hexagonal | 6.92 | 3.84 | 704 | 831 | 49.4 | 53.3 |
| $\mathbf{BaNi_2Fe_{16}O_{27}}$ | hexagonal | 1.78 | 3.49 | 818 | 771 | 58.2 | 54.2 |
| **MnAl** | tetragonal | 1.61 | 1.38 | 650 | 642 | 128.0 | 103.6 |
| **MnBi** | hexagonal | 1.83 | 2.16 | 633 | 622 | 70.0 | 60.1 |

We also tested a structurally intriguing compound, $CrPt_5P$, which adopts a layered tetragonal *P4/mmm* structure with c/a of 1.762, consisting of $CrPt_3$-like slabs separated along the c-axis by P-containing layers. For $CrPt_5P$, the ML model predicts an MAE of 2.47 $MJ.m^{-3}$, which falls within the experimental equivalent range of approximately 1.75 $MJ.m^{-3}$ at 300 K to 2.75 $MJ.m^{-3}$ at 2 K. This close agreement indicates that the model captures the unusually strong easy-plane anisotropy associated with the layered tetragonal structure and Pt-driven SOC (~2K) [**42**].

We further evaluated two RE-free ferromagnets ZrMnP and HfMnP, which crystallize in the orthorhombic TiNiSi-type *Pnma*-structure, with c/a ~ 1.170 and 1.171, respectively [**43**]. Using the measured structural parameters, the ML model predicts MAE magnitudes of approximately 0.88 $MJ.m^{-3}$ for ZrMnP and 1.77 $MJ.m^{-3}$ for the experimentally refined HfMnP composition. Converting the experimentally measured hard-axis anisotropy fields using $K \sim M_SB_A/2$ gives corresponding experimental anisotropy energies of approximately 0.92 $MJ.m^{-3}$ for ZrMnP and 2.29 $MJ.m^{-3}$ for HfMnP [**43**], indicating good agreement for ZrMnP while a modest underprediction for HfMnP. The reported

DFT values are 0.49 $MJ.m^{-3}$ for ZrMnP and 1.78 $MJ.m^{-3}$ for disordered HfMnP (compared with 1.43 $MJ.m^{-3}$ for ideal stoichiometric HfMnP), placing the ML prediction for HfMnP remarkably close to the disorder-aware DFT result [**43**].

## 3.4. Tetragonal Fe-Co-X – search of critical element reduced PM

Tetragonal Fe-Co is an attractive rare-earth-free platform because its strongly exchange-split $3\mathrm{d}$ network combines high $M_S$ and $T_C$ with the possibility of substantial uniaxial anisotropy when cubic symmetry is broken. First-principles calculations showed that tetragonal distortion can bring minority-spin $d_{xy}$ and $d_{x^2-y^2}$ states close to the Fermi level, producing a large imbalance between SOC-mediated virtual transitions for in-plane and out-of-plane magnetization [**15**]. Experimentally, $Fe_{0.36}Co_{0.64}$/Pt superlattices reached an MAE of approximately 2.6 $MJ.m^{-3}$, converted from the reported 210 $\mu eV$ $atom^{-1}$ while retaining a moment of 2.5 $\mu_B$ $atom^{-1}$ at 40 K [**44**]. These results establish the intrinsic potential of tetragonal Fe-Co but also expose its sensitivity to composition, strain and atomic order. Coherent-potential calculations show that chemical disorder broadens the minority-spin states near $E_F$ and can reduce the idealized MAE by several-fold [**45**]. Similarly, carbon-stabilized $(Fe_{0.4}Co_{0.6})_{0.98}C_{0.02}$ films retained $M_S \sim 2.1$ T but exhibited only $|K_u|=0.44 \pm 0.14$ $MJ.m^{-3}$ after partial strain relaxation [**46,47**]. The comparison between the predicted ideal state and experimentally retained anisotropy therefore emphasizes that large Fe-Co MAE requires simultaneous control of c/a band filling, chemical order and defect broadening.

Understanding the Fe-Co composition space is strategically relevant because cobalt is included in the 2023 U.S. Department of Energy critical-material assessment [**48**]. Identifying substitutions that preserve $J_s$, $T_C$, and anisotropy while reducing Co addresses the coupled objectives of tetragonal hard-magnet design and reduced dependence on a supply-constrained element. The imposed Fe-sublattice path, X@Fe, is $(\mathrm{Fe}_{1-y}\mathrm{X}_y)\mathrm{Co}$, whereas the Co-sublattice path, X@Co, is $\mathrm{Fe}(\mathrm{Co}_{1-y}\mathrm{X}_y)$. At $y = 0.05$, both paths contain 2.5 at.% X, but only X@Co reduces the overall Co fraction from 0.500 to 0.475. Site preference and local exchange or orbital anisotropy require explicit ordered-supercell calculations; they are not resolved by the composition-only auxiliary models.

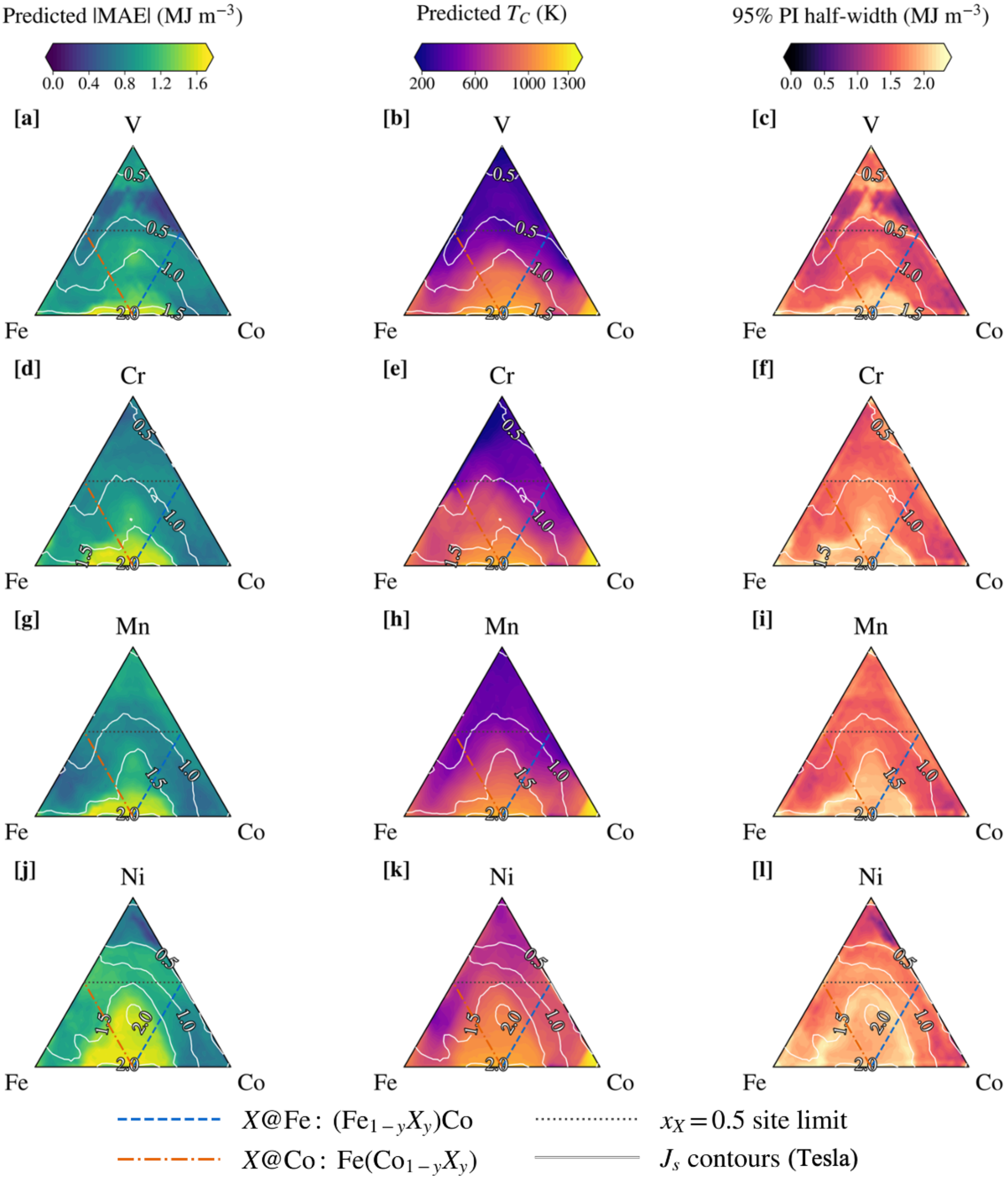

**Figure 4.** Prototype-conditioned $\mathbf{L1_0}$ Fe–Co–X maps for X = V (a–c), Cr (d–f), Mn (g–i), and Ni (j–l). The first column shows predicted $|\boldsymbol{K_u}|$ (a, d, g, j; $\mathbf{MJ\ m^{-3}}$), the second predicted $\boldsymbol{T_C}$ (b, e, h, k; K), and the third the calibrated 95% MAE prediction-interval half-width (c, f, i, l; $\mathbf{MJ\ m^{-3}}$). White contours in all panels show density-conditioned saturation polarization $\boldsymbol{J_s}$ (T). Blue dashed lines denote X@Fe, $\mathbf{(Fe_{1-y}X_y)Co}$, and orange dash-dot lines denote X@Co, $\mathbf{Fe(Co_{1-y}X_y)}$. The dotted line at $\boldsymbol{x_X = 0.5}$ marks the maximum composition accessible by replacing one sublattice. These are imposed site paths, not predictions of site occupancy.

The updated $L1_0$-conditioned Fe-Co-X maps resolve predicted $|K_u|$, $T_C$, and anisotropy prediction-interval half-widths, with $J_s$ contours in tesla on every panel (**Fig. 4a-l**). For the FeCo reference, $|K_u| = 1.70\ \mathrm{MJ\ m^{-3}}$, $T_C = 1219\ \mathrm{K}$, and $J_s = 2.07\ \mathrm{T}$ (**Table 4**). The latter is estimated using $J_s = \mu_0 \rho_{\mathrm{mix}} M_s$, as described in **Section 2.6**. Its high polarization and ordering temperature are consistent with strong Fe–Co exchange, whereas the predicted anisotropy is compatible with the tetragonal-distortion mechanism of Burkert et al. [**15**]. Narrow minority-spin states near the Fermi energy make anisotropy sensitive to electron count, distortion, and chemical order; such local effects are not explicitly resolved by the surrogate models.

The early- and middle-3d additions generate different property trade-offs (**Fig. 4a-i**). For the Fe-sublattice V path, $Fe_{0.475}Co_{0.5}V_{0.025}$ gives $|K_u| = 1.59$ MJ m$^{-3}$, $T_C = 1220$ K, and $J_s = 1.59$ T (**Fig. 4a-c**; **Table 4**). The nominal 1 K increase in ordering temperature is negligible relative to prediction uncertainty, while polarization and anisotropy decline. Cr and Mn substitutions show chemistry-dependent losses in saturation and ordering temperature (**Fig. 4d-i**), consistent with the sensitivity of local moments and exchange alignment to concentration and coordination. Among the examined dilute Fe-site substitutions, Ni retains the highest polarization: $Fe_{0.475}Co_{0.5}Ni_{0.025}$ gives $J_s = 1.82$ T, $|K_u| = 1.68$ MJ m$^{-3}$, and $T_C = 1141$ K (**Fig. 4j-l**; **Table 4**). The relatively high moment is compatible with late-3d ferromagnetic chemistry, although changes in band filling can shift the electronic states responsible for tetragonal anisotropy [**15**].

**Table 4.** Prototype-conditioned candidates selected from the $\mathbf{L1_0}$ Fe–Co–X chemical space (X = V, Cr, Mn, Ni, and Zn). Saturation values retain the native mass-specific units ($\mathbf{A\ m^2\ kg^{-1}}$); Fig. 4 shows the corresponding density-conditioned $\boldsymbol{J_s}$ contours for V, Cr, Mn, and Ni.

| Candidate | Screen | $\lvert K_u\rvert_{ML}$ | $T_{C, ML}$ (K) | $M_{S, ML}$ | Interpretation |
|---|---|---|---|---|---|
| $Fe_{0.50}Co_{0.50}$ | $L1_0$ parent | 1.70 | 1219 | 197 | **Prototype**: High-$J_s$/high-$T_C$ |
| $Fe_{0.475}Co_{0.50}Zn_{0.025}$ | $L1_0$, X@Fe | 1.72 | 1141 | 153 | Marginal mean-MAE trade-off |
| $Fe_{0.475}Co_{0.50}V_{0.025}$ | | 1.59 | 1220 | 152 | No resolved $T_C$ improvement |
| $Fe_{0.475}Co_{0.50}Ni_{0.025}$ | | 1.68 | 1141 | 173 | Best polarization among dilute paths |
| $Fe_{0.50}Co_{0.475}Ni_{0.025}$ | $L1_0$, X@Co | 1.68 | 1140 | 170 | **Co-reduction:** modest property losses |
| $Fe_{0.50}Co_{0.475}Mn_{0.025}$ | | 1.63 | 1140 | 167 | **Co-reduction:** composition-conditioned trade-off |
| $Fe_{0.50}Co_{0.475}Cr_{0.025}$ | | 1.63 | 1159 | 166 | **Co-reduction:** reduced magnetization |
| $Fe_{0.50}Co_{0.475}V_{0.025}$ | | 1.60 | 1217 | 150 | **Co-reduction:** highest $T_C$ |

The Co-reduction paths reveal a further composition-dependent trade-off. Replacing 2.5 at.% of Co with Ni gives $Fe_{0.50}Co_{0.475}Ni_{0.025}$, with $|K_u| = 1.68$ MJ m$^{-3}$, $T_C = 1140$ K, and $J_s = 1.79$ T using the **Fig. 4** density convention (**Table 4**). This is slightly below Ni@Fe in polarization, with essentially unchanged mean anisotropy. At the same Co-reduction level, Mn@Co and Cr@Co give $|K_u| \approx 1.63$ MJ m$^{-3}$ and $J_s = 1.75$ and 1.73 T, respectively. V@Co preserves the highest predicted $T_C$ (1217 K) among these Co-reduced paths, but gives $J_s = 1.57$ T and $|K_u| = 1.60$ MJ m$^{-3}$. The nominal changes do not establish simultaneous three-property improvement, and the ordering of closely spaced means should not be overinterpreted given the broad intervals.

Taken together, **Fig. 4** and **Table 4** indicates that tetragonal FeCo provides a favorable scope for tuning of all three intrinsic properties. Dilute substitution primarily tunes band filling, tetragonal strain, chemical order and exchange while degrading at least one competing objective. In particular, Ni@Co provides a potentially useful Co-reduction pathway with relatively modest losses in mean $J_S$ and $|K_u|$, whereas V@Co better preserves $T_C$ but incurs a larger polarization penalty. The predicted properties show good correlations with existing experimental trends, which need to be evaluated more carefully as site-specific hypotheses for ordered-supercell calculations of relaxed c/a, exchange constants and fully relativistic signed MAE to confirm three-property superiority.

## 3.5. Pareto-front analysis of predicted PMs comparing state-of-the-art magnets

The three-objective Pareto analysis (**Fig. 5a**; **Table S8**) compares anisotropy, native mass-specific saturation, and Curie temperature, as defined in **Section 2.7**. The reference-only front contains 34 nondominated compounds, whereas the augmented front contains 38 points, comprising 32 reference compounds and six virtual candidates. **Figure 5a** projects these assignments in $|K_u|$–$J_s$ space, with $T_C$ encoded by color; **Fig. 5a$_1$** separately enlarges the Fe-Co-Ni site paths relative to the equiatomic parent. Among the experimental benchmarks, $SmCo_5$ defines the extreme-anisotropy regime. Its literature properties of $|K_u| \approx 17.2\ \mathrm{MJ\,m^{-3}}$, $J_s \approx 1.08\ \mathrm{T}$, and $T_C = 1023\ \mathrm{K}$ [**49**] illustrate the stronger polarization–anisotropy combination possible in well-characterized samples relative to the raw dataset coordinate near 0.72 T. The literature comparison contextualizes the plotted records rather than reassigning front membership.

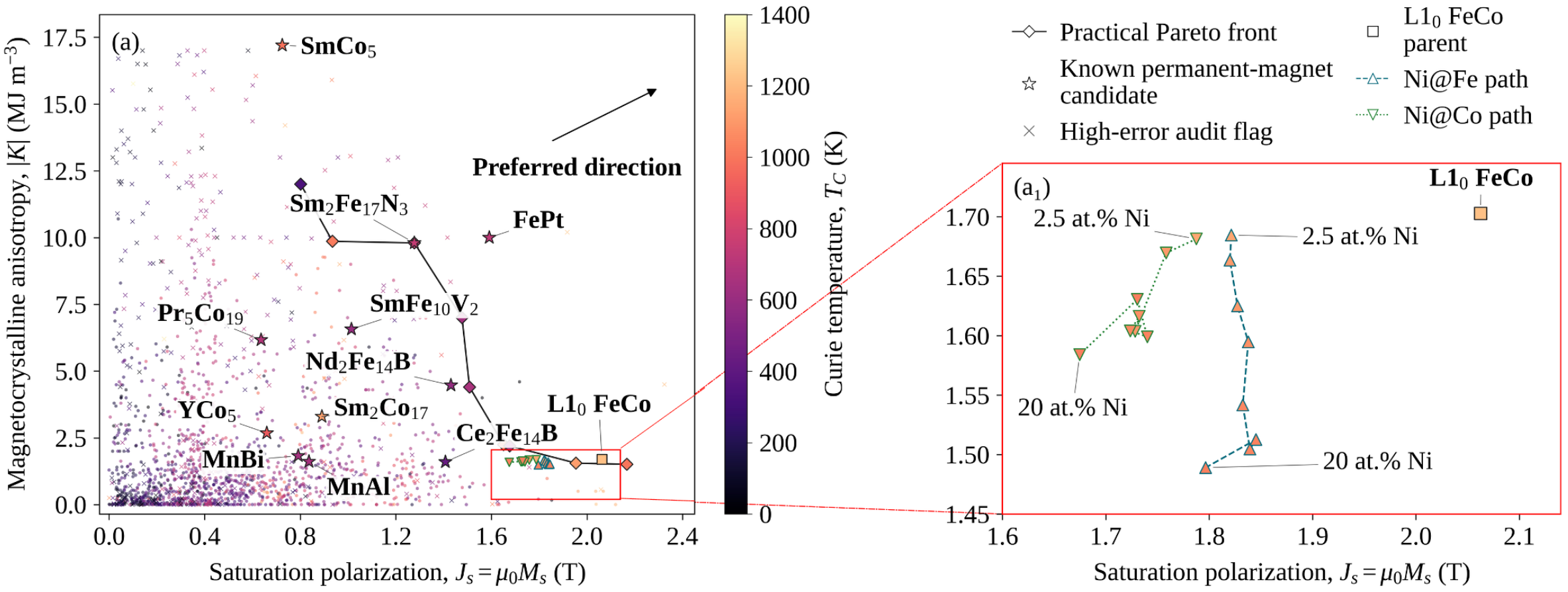

**Figure 5.** (a) Three-property Pareto projection in anisotropy–saturation-polarization space, $\mathbf{|K_u|}$–$\mathbf{J_s}$, with $\mathbf{T_C}$ encoded by color. Stars identify known permanent-magnet candidates, diamonds mark practical Pareto-front points, the square denotes the predicted tetragonal $\mathbf{L1_0}$ FeCo parent, and crosses identify high-error audit records. ($a_1$) Separate enlarged view of the region indicated by the red box, showing the $\mathbf{L1_0}$ Fe-Co-Ni substitution paths on the Fe (upward triangles, blue dashed line) and Co (downward triangles, green dotted line) sublattices relative to the FeCo parent. Front membership is based on property means (Section 2.7); the enlargement illustrates trade-offs rather than statistically resolved improvements. Corresponding prediction intervals and memberships are reported in Tables S7 and S8.

Conversely, $Sm_2Fe_{17}N_3$ provides a balanced experimental benchmark, where interstitial nitridation simultaneously elevates $T_C$, magnetization, and anisotropy relative to parent $Sm_2Fe_{17}$ [**50**]. While the raw data positions it near $M_S$ ~ 0.94 T and $|K_u|$ ~ 9.9 $MJ.m^{-3}$, a fully nitrided sample yields $M_S$ ~ 1.51 T and $T_C$ ~ 746 K (anisotropy field ~ 21 T, translating to an effective anisotropy of 12.6 $MJ.m^{-3}$ that aligns well with the calculated 13.5 $MJ.m^{-3}$. Accounting for full nitridation shifts $Sm_2Fe_{17}N_3$ upward and rightward, making it an exceptionally strong compromise between anisotropy and polarization; its primary limitation remains processing and thermal decomposition boundaries rather than its intrinsic property vector. Meanwhile, $Sm_2Co_{17}$ occupies a distinct operational envelope; though its anisotropy is lower than $SmCo_5$, its true literature metrics $M_S$ ~ 1.2 T, $T_C$ ~ 1190 K position it as an optimal high-operating-temperature candidate rather than an anisotropy maximizer.

Notably, $Nd_2Fe_{14}B$ remains the benchmark for high-$J_S$, moderate-anisotropy performance [**34**], whereas tetragonal FeCo occupies a structurally conditional high-$J_S$/high-$T_C$ regime [**15**]. Our dataset positions $Nd_2Fe_{14}B$ at ~ 1.51 T and 4.4 $MJ.m^{-3}$, closely matching room-temperature literature values ($M_S$ ≈ 1.6 T, $K_1$ ≈ 4.9 $MJ.m^{-3}$, $T_C$ ≈ 588 K) [**34**]. While this confirms its status as a robust reference, its relatively low $T_C$ prevents it from dominating Co-rich or FeCo-based candidates intended for high-temperature operations. Conversely, the tetragonal Fe-Co parent phase defines the opposite extreme, combining near-maximal polarization and ordering temperatures with only moderate anisotropy. Although experimental Fe-Co superlattices demonstrate large moments and perpendicular anisotropy, ordinary bulk FeCo adopts a magnetically soft bcc geometry. Consequently, the FeCo candidate must be classified as structurally metastable; its apparent Pareto dominance is entirely conditional on stabilizing the tetragonal distortion in a thick-film or bulk geometry.

The ML-predicted $Pr_2Fe_{14}X$ derivatives (X = N, C, O) occupy a potentially useful high-$M_S$, intermediate-$|K_u|$ envelope, offering property balance rather than a new single-coordinate extreme. Promoting these candidates to the global front requires four rigorous validation checks: dynamic and thermodynamic phase stability, preservation of the 2:14:1 crystal structure, uncertainty-aware statistical superiority over $Nd_2Fe_{14}B$ and $Sm_2Fe_{17}N_3$, and the retention of anisotropy at operating temperatures. Ultimately, $SmCo_5$ remains the extreme anisotropy and high-temperature standard, tetragonal FeCo is a structurally conditional high-magnetization reference, $Nd_2Fe_{14}B$ offers the strongest balanced experimental baseline, and $Sm_2Co_{17}$ acts as a high-temperature intermediate anchor. The ML-predicted Fe-Co-X and $Pr_2Fe_{14}X$ compounds must therefore be evaluated by their ability to populate unexploited gaps between these established experimental anchors once phase stability and prediction uncertainties are fully integrated.

## Discussion

The feature hierarchy identified here is consistent with physics-informed materials-ML frameworks in which predictive transfer depends not only on volume of data, but on representations that encodes underlying relativistic and crystal-field physics rather than simple composition metrics [**20,51-53**]. While heavy elements and RE-TM chemistry provide strong SOC and partially unquenched orbital moments required for high MAE, as large atomic number is an insufficient criterion. Instead, the directional energy imbalance is dictated by non-linear interactions between CF splitting, Stevens factors, spin moment, orbital anisotropy, and tetragonality that collectively modulates the matrix elements connecting occupied and unoccupied states. The high-throughput searches for PMs have shown that chemically informed screening can identify promising regions of composition space, while also remaining sensitive to structural assumptions and descriptor completeness [**54**]. The importance of $T_C$ and $M_S$ reflects the coupled nature of PM design, where exchange must sustain magnetization at the operating temperature, whereas anisotropy must remain large enough to overcome the $M_S$ dependent demagnetizing penalty [**19,20**]. The family indicators therefore encode distinct mechanisms including *4f* single-ion anisotropy, ferrite CFs, and *3d* exchange, but also work as as statistical shortcuts. The performance drop from interpolation $R^2 > 0.60$ to chemistry-grouped $R^2=0.506$, together with broad prediction intervals, reveals that out-of-domain discovery is limited by missing phase-resolved structural inputs, local site occupancy, orbital-moment anisotropy, and exchange parameters, particularly in Sm-Co and $ThMn_{12}$ derived systems.

The auxiliary surrogates provide composition-conditioned estimates, not phase-resolved exchange or saturation calculations. Their empirical global coverage does not imply uniform calibration across all chemistries, and overlap between auxiliary training compositions and the MAE master table should not be interpreted as an independent experimental validation. Likewise, the improvement in accuracy associated with the full descriptor representation is not separable from model choice, target definition, and cohort refinement without a controlled ablation on identical folds. The present evidence therefore supports physically grounded screening and conditional transfer rather than a universal or causally validated predictor of anisotropy.

Consequently, this framework is best deployed for uncertainty-aware candidate triage rather than as a universal calculator. The 356 high-error records may reflect multi-phase contamination, divergent experimental conditions, sample form variations, or inconsistent computational protocols in the source literature. Future data curation must therefore explicitly capture space groups, precise lattice parameters, and source-level measurement uncertainties using standardized material data infrastructures like pymatgen and the Materials Project [**55,56**]. Predicted candidates are most viable when their lower MAE bound safely exceeds the $M_S$-dependent magnetic hardness threshold ($|K| >1$), $T_C$ surpasses operational demands, and $M_S$ satisfies bulk energy-density targets. Given that anisotropy scales down steeply with thermal fluctuations, these metrics should eventually be evaluated using explicit temperature-dependent models rather than static 0 K or RT calculations [**57**]. Furthermore, our site-specific virtual screening highlights the critical need for localized prototype descriptors; in L10 FeCo, X@Fe and X@Co substitutions alter entirely distinct sublattices, exchange pathways, and localized orbital anisotropies, whereas $RE_2TM_{14}X$ metrics are heavily driven by interstitial coordination and localized *4f* crystal fields. This multi-objective Pareto screening, sequenced with ordered-supercell electronic structure calculations, thermodynamic convex-hull filters [**58**], and active-learning loops, provides a rigorous, defensible pipeline from high-throughput virtual screening to high-fidelity experimental validation.

## 4. Conclusions

We developed a physics-informed, uncertainty-aware machine learning workflow utilizing 1,779 unique magnetic compounds. By leveraging NEMAD enrichment and external Extra-Trees surrogates, we secured complete $T_C$ and $M_S$ coverage alongside calibrated uncertainties. The physics-guided representation encodes stoichiometry, elemental statistics, non-linear SOC/CF interactions, auxiliary magnetic properties, and categorical family indicators. Following a cross-fitted high-error audit, the model evaluated on the refined 1,423-compound cohort achieved an $R^2$ of 0.651 on a held-out random test, 0.662 under random cross-validation, and 0.506 under stringent chemistry-grouped transfer. Crucially, the 95% prediction intervals maintained statistically calibrated empirical coverage across both regimes, providing a reliable foundation for uncertainty-aware screening rather than simple point predictions.

The MAE framework was used to scan across 6,888 $L1_0$ Fe-Co-X compositions and 1,740 $RE_2TM_{14}X$ configurations, which demonstrates its high-throughput discovery utility. In the Fe-Co-X space, our site-resolved analysis reveals that equiatomic FeCo maintains the strongest intrinsic balance of $T_C$ and $M_S$, while Zn → Fe and V → Fe substitutions modestly improve mean MAE and $T_C$ respectively, no candidate simultaneously optimizes all three targets. Within the $RE_2TM_{14}N$, $Sm_2Co_{14}N$ and its mixed-anion N/C/O derivatives (**Table S7**) emerge as the strongest predicted anisotropy candidates with non-zero lower confidence bounds. The augmented three-property Pareto front comprises 38 compositions, including the FeCo parent, two Fe-Co-X trade-off candidates, and $Pr_2Fe_{14}N/C/O$.

Ultimately, this pipeline is best optimized for uncertainty-aware Pareto ranking, anomaly detection, and active-learning prioritization. Significant limitations remain: the framework predicts the absolute magnitude $|K_u|$ rather than easy-axis orientation, several structural descriptors lack atomic resolution, and the composition-only property surrogates do not fully capture experimental variance or resolve site occupancy. Resolving these coupled relationships among composition, structural site-occupancy, and magnetic ordering demands more explicit structural inputs and phase matching, which warrant a dedicated, separate investigation.

## Data and code availability

The complete reproducibility package accompanying this manuscript contains the revised source table, NEMAD source tables, executed Jupyter notebook, standalone Python programs, model checkpoints, cleaned and enriched feature tables, model-by-model predictions, fold assignments, calibrated intervals, $L1_0$ Fe-Co-X ternary grids with X@Fe and X@Co path labels, $RE_2TM_{14}$(P/C/N/O) substitution matrices, Pareto-front assignments, candidate tables and publication-quality figures.

## CRediT authorship contribution statement

**RU**: Investigation, Data curation, Software, Model development, Visualization, Formal analysis, Writing-original draft, Writing-review and editing. **SD**: Data curation. **PC**: Funding, Writing-review and editing. **YM**: Funding, Writing-review and editing. **RC**: Supervision, Funding, Writing-review and editing. **PS**: Conceptualization, Methodology, Model development, Supervision, Project administration, Formal analysis, Funding, Writing-original draft, Writing-review and editing.

## Acknowledgments

P.S. and Y.M. were supported by the Division of Materials Sciences and Engineering (DMSE), Office of Basic Energy Sciences, Office of Science, U.S. Department of Energy (DOE). R.U. acknowledges support by the U.S. Department of Energy, Office of Science, Science Undergraduate Laboratory Internships program (SULI). Ames National Laboratory is operated for the U.S. DOE by Iowa State University of Science and Technology under Contract No. DE- AC02-07CH11358. The work on creating AI ready magnet database by S.D. and P.S. (in part) was supported by Genesis Seed Grant from US-DOE Office of Science. P.C. was supported by the Laboratory-Directed Research and Development (LDRD) program at Ames National Laboratory. R.C. acknowledges Building A World of Difference Faculty Fellowship, Iowa State University for supporting dataset building effort for this work.

## Declaration of competing interest

The authors declare no competing financial interest.

## Supporting Information

Additional details on data curation and preprocessing, machine-learning methodology, model training and validation, uncertainty quantification, supplementary figures, and tables.

## Graphic Abstract (ToC)

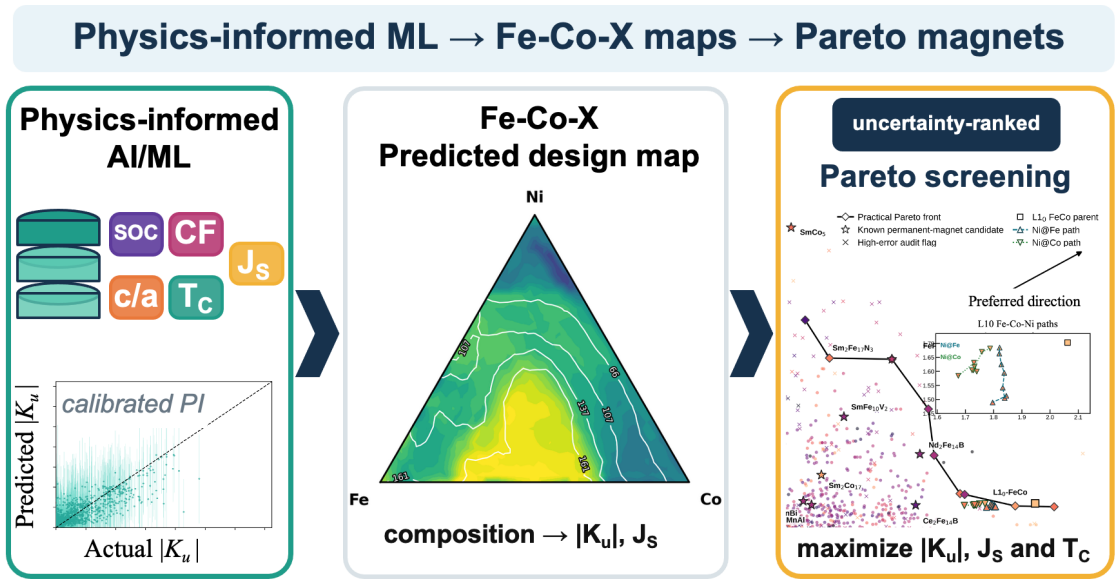